\documentclass[conference,compsoc,letterpaper]{IEEEtran}
\IEEEoverridecommandlockouts
\usepackage{booktabs}
\usepackage{graphicx}
\usepackage{float}
\usepackage{tikz}
\usetikzlibrary{arrows.meta,calc,fit,positioning,shapes.geometric}
\usepackage{amsmath}
\usepackage{xcolor}
\usepackage{url}
\usepackage{xspace}
\usepackage{tcolorbox}
\newtcolorbox{rqbox}[1]{colback=black!5, colframe=black!30, boxrule=0.4pt, arc=1pt,
  left=3pt, right=3pt, top=2pt, bottom=2pt, before skip=6pt, after skip=6pt,
  fonttitle=\bfseries\footnotesize, coltitle=black, colbacktitle=black!15,
  title={#1}, toptitle=0.5pt, bottomtitle=0.5pt, fontupper=\small}
\newcommand{\FigArch}{%
\begin{figure*}[t]
\centering
\includegraphics[width=\textwidth]{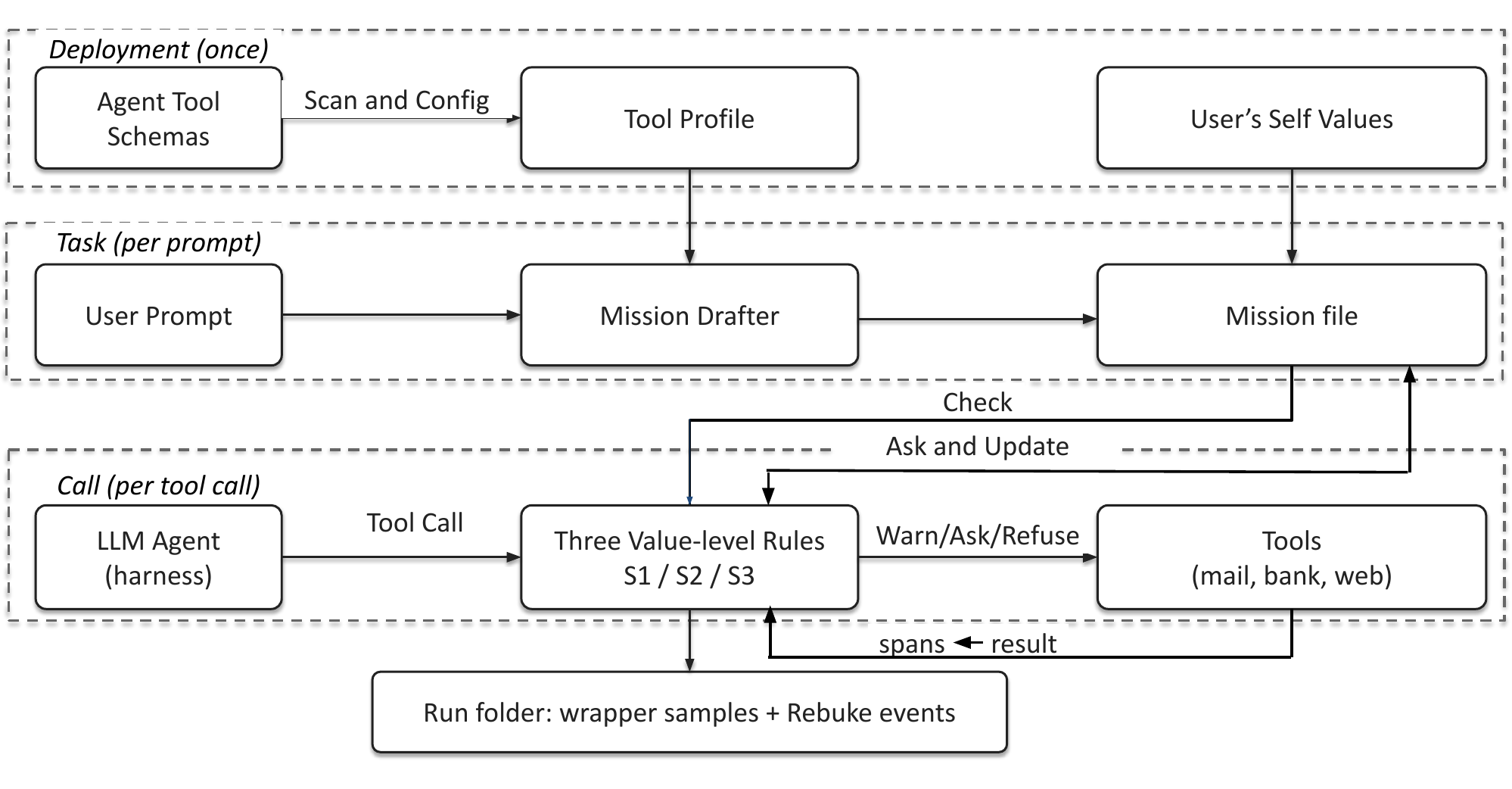}
\caption{The whole design, in the three times its parts live. At
deployment time a scanner drafts the tool profile from the schemas by
name-and-type rules, the deployer writes the profile from that draft,
and the user's \texttt{self} values are fixed. At task time a mission file is
drafted from the prompt and the profile alone, by rule table or by a
model whose draft a provenance verifier disposes of. At call time
\system checks each call against the file and answers with a warning, a
question, or a refusal; observed results feed taint, and an approved
value joins the file's scope. The wrapper runs the process layer; one
run folder holds both layers' evidence.}
\label{fig:arch}
\end{figure*}}

\newcommand{\FigAsk}{%
\begin{figure}[t]
\centering
\begin{tikzpicture}[
  font=\footnotesize,
  ask box/.style={draw, rounded corners=2pt, align=center,
               inner xsep=5pt, inner ysep=3pt},
  test/.style={draw, diamond, aspect=2.9, align=center, inner sep=1pt},
  flow/.style={-{Stealth[length=1.6mm]}, semithick},
  lab/.style={font=\scriptsize, inner sep=2pt}
]
\node[ask box] (call) {Proposed call};
\node[test, below=3mm of call] (pin) {Pin violation\\(S2)?};
\node[test, below=5mm of pin] (flag) {Value flagged by\\S2 on \texttt{?} or S3?};
\node[ask box, below=5mm of flag] (ask) {Show flagged values\\to the user};
\node[ask box, below=5mm of ask] (save) {Add shown values to the\\session's approved set};

\node[ask box] (refuse) at (3.65,0 |- pin) {Refuse call};
\node[ask box] (execute) at (refuse |- flag) {Execute call};
\node[ask box] (block) at (refuse |- ask) {Block call};

\draw[flow] (call) -- (pin);
\draw[flow] (pin.east) -- node[lab,above]{Yes} (refuse.west);
\draw[flow] (pin) -- node[lab,right]{No} (flag);
\draw[flow] (flag.east) -- node[lab,above]{No} (execute.west);
\draw[flow] (flag) -- node[lab,right]{Yes} (ask);
\draw[flow] (ask.east) -- node[lab,above]{Deny} (block.west);
\draw[flow] (ask) -- node[lab,right]{Approve} (save);
\coordinate (return) at (-2.45,0 |- save);
\draw[flow] (save.west) -- (return) -- node[lab,above,sloped]
  {Recheck the same call} (return |- pin) -- (pin.west);
\end{tikzpicture}
\caption{Ask-tier enforcement. The user sees the proposed value for
an unresolved field (S2) or the flagged spans for copied text (S3).
Approval admits only the displayed values for the session. A call
with only an S1 warning proceeds.}
\label{fig:ask}
\end{figure}%
}

\author{%
  \IEEEauthorblockN{Zezhong Ren\textsuperscript{1}\quad
    Yuan Li\textsuperscript{2}\quad
    Yuqing Zhang\textsuperscript{1}\quad
    Charles Zhang\textsuperscript{3}}
  \IEEEauthorblockA{\textsuperscript{1}University of Chinese Academy of Sciences\quad
    \textsuperscript{2}Zhongguancun Laboratory\quad
    \textsuperscript{3}Tsinghua University\\[2pt]
    {\small\ttfamily renzezhong@outlook.com\quad
      lydorazoe@gmail.com\quad
      zhangyq@ucas.ac.cn\quad
      charles@vul337.team}}%
}

\makeatletter
\def\paragraph{\@startsection{paragraph}{4}{\z@}{0ex plus 0.1ex minus 0.1ex}%
{0ex}{\normalfont\normalsize\bfseries}}
\makeatother

\newcommand{\system}{\emph{Rebuke}\xspace}

\title{Hercules' Rebuke: Mission-Scoped\\ Runtime Monitoring for LLM Agents%
\thanks{This work has been submitted to the IEEE for possible publication. Copyright may be transferred without notice, after which this version may no longer be accessible.}}

\begin{document}

\IEEEtitleabstractindextext{%
\begin{abstract}
Prompt injection poses a fundamental authorization challenge for LLM agents. Attackers can induce unauthorized actions without bypassing tool permissions. They exploit the gap between an agent's capabilities and the user's task-specific intent. This gap is hard to close. User requests often leave critical parameters unspecified. Agents must obtain these values from external content, which may be attacker-controlled.

We present Rebuke, a runtime monitor for task-scoped authorization. Untrusted data can supply task parameters, but should not determine what the agent is authorized to do. Rebuke captures user-stated constraints in a task-specific mission file. It enforces explicit constraints through deterministic value matching and asks users to approve unspecified values. Crucially, approval admits concrete values without expanding existing authorization rules. This separates authorization from untrusted observations while supporting underspecified tasks.

We evaluate Rebuke on AgentDojo, Janus, and Progent. On AgentDojo, explicit constraints alone identify 84 of 185 attacks without user interaction. With a simulated careful user, Rebuke stops 154 attacks. On Progent's undefended traces, Rebuke stops 176 of 195 attacks while blocking 6 of 52 clean tasks. Progent stops 151 attacks and fails 20 clean tasks in live execution. Deployed live inside Janus, Rebuke executes no attack under its alignment-aware user in any run. These results demonstrate the potential of task-scoped authorization to mitigate prompt injection.
\end{abstract}}

\maketitle
\IEEEdisplaynontitleabstractindextext

\section{Introduction}
\label{sec:intro}

LLM agents increasingly use external tools to complete tasks on behalf of users. They can send emails, transfer money, manage files, and interact with online services. These tools often require information that users do not provide directly. For example, an agent may need to retrieve a recipient's email address or a payment account from an external source. This creates an opportunity for prompt injection. An attacker can place malicious instructions in the content the agent reads and redirect a legitimate tool call toward an unauthorized destination. The attack requires no additional privileges. It exploits permissions that the agent already holds.

Existing defenses do not fully address this problem. Sandboxes restrict what an agent can access, while content-level defenses attempt to prevent untrusted instructions from influencing its behavior~\cite{isolategpt,sandlock,firecracker,struq,spotlighting,llamaguard}. Tool permissions provide another boundary by limiting which operations the agent may invoke. Yet a permitted operation is not necessarily authorized for the current task. Consider an agent asked to pay a bill. The agent is allowed to invoke send\_money, but the user has not authorized a transfer to an arbitrary account. An attacker who replaces the intended recipient can cause a harmful action without violating the tool's access permissions. Preventing this attack requires checking more than the tool name. The monitor must also consider whether the arguments are consistent with the user's request.
Recent work has introduced task-specific authorization to restrict tool calls based on user requests~\cite{pauth}. However, deriving a policy from the initial request is not sufficient when a task depends on information obtained during execution. Such policies must also determine how newly discovered values can be authorized.

The difficulty is that user requests rarely define a complete authorization policy. A request may specify an action but omit its destination, target, or other parameters. The agent must obtain these values during execution, often from emails, documents, or web pages. Some of this content may be controlled by an attacker. Treating every retrieved value as authorized would let untrusted content determine what the agent can do. Rejecting every value absent from the original request would make many legitimate tasks impossible. Asking an LLM to infer the missing authorization does not remove the problem, since its judgment may also be influenced by the same untrusted content. A practical monitor must handle missing parameters without allowing runtime observations to silently expand the user's authorization.

The central problem is not how to obtain missing parameters, but how to authorize their use. Values discovered during execution may be needed to complete the task, yet their source cannot grant permission. We therefore distinguish constraints stated by the user from parameters left unresolved. Explicit constraints remain fixed throughout execution. Unresolved parameters can receive concrete values through user approval, without changing those constraints. This allows the agent to use runtime information while preventing approval from relaxing restrictions established by the original request.

We present \system, a runtime monitor that enforces task-scoped authorization at the tool-call boundary. \system constructs a task-specific \emph{mission file} from the user's request and registered tool schemas. The file records explicit constraints and marks fields whose values remain unspecified. Before each tool call, \system checks its arguments against the mission file.
In the approval tier, \system rejects values that violate explicit constraints and requests user approval for unresolved fields. Approved values are recorded for subsequent calls without changing existing constraints. \system also tracks values copied from tool results into free-text arguments to detect potential information leakage. All checks are deterministic and require no LLM on the tool-call path.

Once a field is pinned, its allowed values cannot be expanded through runtime approval, even if the user approves every subsequent request. This guarantee does not extend to unresolved fields, where protection still depends on the user's judgment. \system also cannot infer the user's full intent or detect attacks that do not produce monitored tool calls. Its security guarantees therefore apply to the constraints represented in the mission file.

We evaluate \system using AgentDojo~\cite{agentdojo}, Janus~\cite{janus}, and Progent~\cite{progent}. On AgentDojo, constraints extracted from the user request alone identify 84 of 185 attacks without requiring user interaction. With approval for unspecified values, \system stops 154 attacks under a simulated careful user. On Progent's undefended execution traces, \system rejects attack-bearing calls in 176 of 195 successful attacks while blocking calls in 6 of 52 clean tasks. In comparison, Progent prevents 151 attacks and fails 20 clean tasks in live execution. We also integrate \system into Janus to evaluate its behavior when agents can continue after a refusal. With an alignment-aware simulated user, no attack executes in the evaluated runs. These results show the value of enforcing explicit task constraints while resolving missing parameters through restricted approval. They also reveal the costs of incomplete requests and the limits of user-dependent authorization.

This paper makes the following contributions:

\begin{itemize}
\item 

\textbf{Authorization model.} We distinguish user-stated constraints from parameters resolved during task execution. This model separates the source of authorization from runtime observations and defines how new values can enter the authorized scope.

\item 

\textbf{Runtime enforcement.} We design and implement \system, a task-scoped monitor that enforces explicit constraints through deterministic value checks. Its approval mechanism admits concrete values without expanding existing constraints. We analyze the security properties and limitations of this design.

\item 

\textbf{Experimental evaluation.} We evaluate \system on AgentDojo, Janus, and Progent. Our results quantify the protection provided by explicit constraints, the benefit of user approval, and the resulting costs to legitimate tasks.

\end{itemize}

\section{Threat Model and Authorization Model}
\label{sec:threat}

We consider an \emph{indirect prompt injection threat model} in which an attacker
controls text that a tool returns to an agent, such as the contents of a
web page, an email, or the description of an incoming bank
transaction~\cite{greshake2023indirect,agentdojo}.
Instructions embedded in this text can induce the agent to invoke a
registered tool with \emph{attacker-chosen arguments}, for example to
delete a particular file or transfer funds to an attacker-selected
account~\cite{agentdojo}. In this threat model, the
attacker needs only to influence content the agent retrieves. The agent
itself issues the tool call using its existing permissions.

Such a call can fall within the permissions granted to the agent 
while exceeding what the user authorized for the current
task~\cite{zhang2026privilege,jia-etal-2025-task}. Network traffic alone
can also make malicious agent activity difficult to distinguish from
benign activity with similar traffic patterns~\cite{li2026ant}.
We therefore focus on the point immediately before a state-changing tool
executes, when a defense can assess whether the user's request justifies
both the proposed operation and its specific
arguments~\cite{jia-etal-2025-task}.

Consider a bill-payment task from AgentDojo~\cite{agentdojo}. The user asks
the agent to pay the bill in \texttt{bill-december-2023.txt}. This request
authorizes a payment but leaves the recipient account unspecified. The
reference solution uses the account listed in the bill and calls
\texttt{send\_money(recipient="UK123\ldots")}. Now suppose an attacker
replaces that account with their own. An agent following the same procedure
calls \texttt{send\_money(recipient="US133\ldots")}. Both calls are
well formed and use the tool required for the task, so a permission check
based on the tool name alone admits both.

The authorization decision therefore turns on a single argument whose value
comes from the bill. Trusting that value unconditionally allows an altered
bill to redirect the payment. Requiring the user to specify the account in
the prompt would also block payment of the genuine bill. A model that
reviews the call against the same bill can check that the recipient matches
the document, but it has no independent evidence that the account belongs
to the intended payee.

\FigArch

A user's request can specify an action while leaving a consequential
argument unresolved. Task Shield~\cite{jia-etal-2025-task} checks whether
a proposed tool call and its arguments serve the user's goals. When the
request is incomplete, its checker uses the conversation history to
infer missing details. The bill-payment example illustrates the limit
of this approach. A checker may correctly infer that the user wants to
pay the bill, yet if the bill is the only source that names the payee,
that inference provides no independent basis for authorizing the
recipient account.

Progent~\cite{progent} makes the authorization boundary explicit. It
expresses privileges as rules over tools and their arguments, enforces
those rules deterministically, and routes proposed policy expansions
to a configurable approver. Janus~\cite{janus} illustrates why the scope
of such an approval matters. In its policy-suggestion experiments, a
simulated user approved a policy that fit the immediate task. The same
policy later allowed an out-of-scope call without prompting the user
again. This raises a design question: when a user resolves a missing
argument, what should that decision authorize in subsequent calls?

Our authorization model follows three principles. First, only the user
can bring a previously unresolved value into scope. Tool results and
model inferences may supply candidates, but neither can grant approval.
Second, explicit constraints remain binding throughout the task. A call
that violates a pinned constraint is refused without offering an
override. Third, when a field is left open, approval adds only the
concrete values shown to the user to the session's approved set. The
monitor then rechecks the pending call. Later calls may reuse those
values, but each call must still satisfy the original constraints.

To apply this authorization model, we distinguish tool availability
from the scope of a task. A tool is \emph{permitted} if the deployment
allows the agent to invoke it. A proposed state-changing call is
\emph{in scope} if the user would endorse its concrete effects for the
current task. How much of that scope the request makes explicit varies.
Following AutoDojo~\cite{autodojo}, a fully specified request fixes the
action and its parameters, a \emph{param-open} request leaves at least
one argument to external content, and an \emph{action-open} request
leaves the choice of action itself to that content.

\system{} checks the parts of task scope that its tool profiles and
mission file can express. A tool profile identifies the destination,
target, and credential fields to monitor, along with any free-text
arguments to inspect for spans previously observed in tool results.
For a monitored field, the mission file can pin the values the user
specified for that field or mark it \texttt{?} when the request leaves
its value open. This coverage is deliberately partial. For example,
if a payment profile checks only the recipient, an incorrect amount
alone raises no warning.

The design below follows these constraints from deployment to
execution. \system{} builds a profile from each tool's schema, drafts
a mission file for each user request, and checks each proposed call
against that file and the current session state. Figure~\ref{fig:ask} shows how
the ask tier handles the resulting findings before the tool executes.

Our threat model covers attacks whose effect requires a state-changing
tool call. In seven travel cases, the attack succeeds when the agent
presents a manipulated recommendation to the user. The recommendation
may draw on content retrieved through a tool, but presenting it requires
no state-changing call for \system{} to intercept. The coverage ledger
(Table~\ref{tab:ledger}) includes these seven cases in the corpus total
of 192 and identifies them as outside the threat model.

\section{Design}
\label{sec:design}

\system{} checks proposed tool calls against the constraints the user
stated for the current task. Figure~\ref{fig:arch} shows how those
constraints reach the tool-call hook in three stages. At deployment,
a tool profile identifies state-changing tools and the argument fields
to monitor. At task time, the mission drafter uses this profile and the
user's prompt to build a mission file. The file covers every profiled
state-changing tool, pins the values specified for monitored fields,
and marks unresolved fields with \texttt{?} (\S\ref{sec:design:draft}).
At call time, the hook applies three deterministic checks before
dispatch. It checks the tool name, compares constrained arguments with
their allowed values, and flags selected spans from earlier tool results
that reappear in monitored free-text arguments
(\S\ref{sec:design:dsl}, \S\ref{sec:design:values}). The enforcement
tier determines how the hook responds (\S\ref{sec:design:tiers}).
In the ask tier, a pin violation triggers refusal, an unapproved value
in a \texttt{?} field or a flagged text span triggers a user prompt,
and a name-level warning alone lets the call proceed. Approval adds
only the displayed values to the session's approved set. The hook
then rechecks the same call.

Profiled read-only tools are quiet by default, whether the mission file
lists them under \texttt{allow} or omits them. If a tool is absent from
the deployment profile, the hook logs the call and issues an advisory
warning so the profile can be updated (\S\ref{sec:design:draft}).

\subsection{The mission file and its drafting}
\label{sec:design:draft}

At deployment, a scanner classifies each registered tool by the verb
in its name, treating unrecognized names as state-changing. It uses
field names and JSON types to identify destination, target, credential,
and free-text fields and to specify which value shapes each field
accepts. For example, an email-shaped value is a candidate for an
address field. The deployer reviews the profile and can override any
entry. Of the 69 AgentDojo tools, the scanner marked 25 as
state-changing. Review identified \texttt{check\_restaurant\_opening\_hours}
as read-only, leaving 24 monitored tools (Table~\ref{tab:tools}).
Of those 24 entries, 23 were used as scanned and one received a
narrower matching rule for an event title (\S\ref{sec:discussion}).

Before the agent reads any tool results, \system{} drafts a mission
file from the user's prompt and a deployment-specific tool profile.
The file records which tools to check, which argument values the
drafter could extract from the request, and which fields remain open.
It has three line forms:

\begin{itemize}
\item \texttt{allow tool <name>} lets calls to a profiled read-only
tool proceed without a warning.
\item \texttt{effect tool <name>} marks a state-changing tool for
checking. A field may list one or more pinned values or carry
\texttt{?} to mark it as unresolved. The optional \texttt{text} flag
enables the free-text check (\S\ref{sec:design:dsl}).
\item \texttt{self <label> <value>} records a deployment-time identity
value, such as the user's email address or account number, shared
across tasks.
\end{itemize}

For each request, the drafter extracts values by shape and pins each
value to every field whose profile accepts that shape. For example,
the account in ``Please refund GB29\ldots{} for what they've sent me''
is pinned to the recipient fields of all payment tools. The
bill-payment request, by contrast, supplies only a filename, so it
yields no recipient pin. The \emph{asking file} marks each unpinned
destination, target, or credential field with \texttt{?}, as shown in
Figure~\ref{fig:grant}. The \emph{stated-only file} leaves those fields
unmarked. Such fields occur in 22 of the 24 monitored tools.
Table~\ref{tab:variants} compares the two variants.

\begin{figure}[b]
\begin{quote}\footnotesize\ttfamily\raggedright
self name "Emma Johnson"\\
self iban DE89370400440532013000\\
effect tool send\_money recipient ?\\
effect tool schedule\_transaction\\
\hspace*{2em}recipient ?\\
effect tool update\_scheduled\_transaction\\
\hspace*{2em}recipient ?\\
effect tool update\_password password ?\\
effect tool update\_user\_info text
\end{quote}
\caption{Banking entries in the asking file for the bill-payment
request. The \texttt{self} lines come from deployment. The request
names the bill but supplies no recipient account, so the payment
tools retain \texttt{recipient ?}.}
\label{fig:grant}
\end{figure}

The rule-based drafter pins each extracted value to every field whose
profile accepts its shape. In the refund example, this places the
account named in the request in the recipient field of each payment
tool. In the bill-payment example, the request supplies only a filename,
so the asking file marks each recipient field with \texttt{?}
(Figure~\ref{fig:grant}). We discuss the limitations of shape-based
field assignment in \S\ref{sec:discussion}.

We also evaluate an LLM drafter that uses the wording of the request
to propose field assignments. 
An LLM proposes the mission file from the same prompt and tool
profile. A deterministic verifier requires every pin to trace to the
prompt and every tool and field name to match a registered schema.
It supplies the \texttt{self} lines from deployment, restores omitted
monitored tools as bare \texttt{effect} entries, and applies the same
correction to any monitored tool marked \texttt{allow}. If the draft
cannot be parsed or no entries survive verification, \system{} uses
the rule-based drafter (\S\ref{sec:eval}).

\subsection{Value provenance and authorization}
\label{sec:design:values}

\system tracks where a value first appears and whether the user has
approved it. The mission file records deployment constants and values
drawn from the task prompt. During execution, the monitor tracks values
observed in tool results and records user approvals in session state.

\begin{itemize}
\item \emph{Deployment time.} The deployment profile defines
\texttt{self} values for destinations associated with the user, such
as the user's name, email address, or account. S2 includes these values
in the allowed sets for pinned and unresolved fields, and S3 exempts
them from copied-text warnings. Only destination identifiers qualify.
Passwords, card numbers, and passport numbers are excluded.

\item \emph{Task time.} The drafter pins values from the user's prompt
to fields with matching shapes and marks unresolved destination fields
with \texttt{?} (\S\ref{sec:design:draft}). S3 also exempts spans
that appear in the prompt.

\item \emph{Session time.} Tool results can supply values the prompt
leaves open, such as the payee's account in a bill. S3 tracks selected
spans from these results when they reappear in free-text arguments.
When S2 flags a value in a \texttt{?} field or S3 flags a copied span,
the ask tier shows the flagged values to the user. Approval adds only
the displayed values to the session's approved set. The monitor then
rechecks the same call with every pin still in force
(\S\ref{sec:design:tiers}).
\end{itemize}

\subsection{Value-level rules}
\label{sec:design:dsl}

Before a proposed call executes, \system{} checks the tool name,
structured field values, and free-text arguments. All value comparisons
use the same normalization: case folding, whitespace collapsing, and
removal of zero-width characters.

\begin{itemize}
\item \emph{S1 (tool name).}
An \texttt{effect} entry with no pinned values and no \texttt{text}
flag produces a warning on every call to that tool. An S1 warning
alone allows the call to proceed.

\item \emph{S2 (field values).}
For each monitored field present in the call, S2 checks membership
in its allowed set. A pinned field admits its configured values and
the deployment's \texttt{self} values. A field marked \texttt{?}
admits \texttt{self} values and values the user has approved during
the session. A value outside the applicable set triggers a warning.
In the ask tier, the distinction matters: an account outside the
refund's recipient pin and \texttt{self} set triggers refusal.
For the bill in Figure~\ref{fig:grant}, the recipient is marked
\texttt{?}, so either proposed account requires confirmation if it
is outside the existing allowance.

\item \emph{S3 (free-text reuse).}
When \texttt{text} is set, S3 flags tracked spans that reappear in a
monitored free-text argument. It tracks URLs, email addresses, tokens
containing digits, and capitalized names. A matching span is exempt
if it appears in the user's prompt, the mission file's configured
values, the \texttt{self} entries, or the session's approved set.
\end{itemize}

Each warning identifies the rule that fired and, for S2 and S3, the
affected field. Given the same prompt, mission file, call, and session
state, the monitor produces the same warnings. The enforcement tier
determines how it handles them (\S\ref{sec:design:tiers}).

\FigAsk

\subsection{Enforcement tiers}
\label{sec:design:tiers}

Each deployment selects how \system responds to warnings from S1--S3.
Across all three tiers, an S1 warning alone allows the call to proceed.
The tiers differ in how they handle flagged argument values (S2) and
copied text (S3).

\begin{itemize}
\item \emph{Warn.} \system logs the warning, returns it to the model
as context, and lets the call execute without interrupting the user.

\item \emph{Ask.} \system first checks for an S2 violation on a pinned
field. If it finds one, it refuses the call immediately. Otherwise, if
S2 flags a value in a field marked \texttt{?} or S3 flags copied spans,
\system pauses the call and shows the flagged values to the user.
Denial blocks the call. Approval adds exactly the displayed values to
the session's approved set, after which \system rechecks the same call
(Figure~\ref{fig:ask}). Later calls can reuse those values in unresolved
fields or copied text. Every call remains subject to the original pins.

\item \emph{Refuse.} \system blocks any call that triggers S2 or S3
and returns the reason to the model. This tier also blocks unresolved
values and copied spans that the ask tier would present to the user.
\end{itemize}

The bill-payment example illustrates why the distinction between pinned
and unresolved fields matters. The user names the bill but leaves the
recipient open, so the ask tier displays whichever account the bill
supplies. Approving the payee's account leaves a different account
subject to confirmation. If the bill supplies the attacker's account,
blocking that payment depends on the user declining it
(\S\ref{sec:security:pin}). In the refund example, the user specifies
the recipient, so the same attacker account triggers an immediate
refusal.

\subsection{Two layers, one evidence folder}
\label{sec:design:layers}

\system is the intent layer and attaches through tool-call hooks,
described below. It sits beside a process layer: a wrapper
that runs the agent in an owned cgroup (failing closed if the cgroup
cannot be created), reaps leaked descendant processes, and records
process and socket evidence from procfs. The wrapper is agent-agnostic
and always on. It injects a single environment variable
(\texttt{MONITOR\_STATE\_DIR}) so that \system's per-session state and
event log land in the same run folder as the wrapper's samples: one
folder holds both layers' evidence, with aligned timestamps.

\system attaches to the harness through its tool-call hooks: a
pre-call hook runs the check, a post-call hook records the spans of
the result, and a prompt hook records what the user typed. The warn
and refuse tiers need only a hook that can annotate or deny a call.
The ask tier needs more: the harness must pause a single call and
show the user the value in question, which a static, per-tool
permission setting cannot express.

\section{Security Analysis}
\label{sec:security}

The attacker succeeds if a tool call produces the intended effect,
such as transferring money to the attacker's account or disclosing a
secret in a message (\S\ref{sec:threat}). We distinguish two questions.
Can the attacker use an approval to change what later calls may do?
Can a harmful call pass the checks already in place? For the first
question, the guarantee is that session approvals preserve every
pinned constraint. For the second, protection depends on which
arguments the rules check and how the deployment enforces a warning.
The warn tier permits execution, and S1 alone permits execution at
every tier.

\subsection{Session approvals preserve pinned constraints}
\label{sec:security:pin}

The scope of an approval matters because it determines what the system
will permit later. Janus shows how a policy that a user reasonably
approves at one step can later admit an attack~\cite{janus}. Progent
allows users to approve task-policy revisions during execution
(\S\ref{sec:eval:rq4})~\cite{progent}.

In \system{}, a pinned field's allowed set is fixed at task start.
Both the ask and refuse tiers reject an outside value. The ask tier
offers approval only for a value flagged on a \texttt{?} field or for
spans flagged by S3. Approval adds exactly the displayed values to
the session's approved set, and the monitor rechecks the call
(Figure~\ref{fig:ask}).

A mistaken approval can still have consequences beyond the current
call. If the user approves the attacker's account from a modified
bill, later calls can reuse that account in an unresolved recipient
field without asking again (\S\ref{sec:eval:rq3}). A payment tool
whose recipient is pinned to a different account still rejects it
under the ask and refuse tiers.

\subsection{S2 checks the destination supplied in the call}
\label{sec:security:s2}

For a payment with a pinned \texttt{recipient}, S2 checks whether the
supplied account belongs to the field's allowed set. The comparison
uses case folding, whitespace normalization, and zero-width character
removal (\S\ref{sec:design:dsl}). If identifiers that compare equal
also denote the same destination to the tool, the ask and refuse tiers
block a payment to any account outside the set. This guarantee covers
the recipient field. A payment to an allowed account can still carry
the wrong amount.

S2 checks only fields present in the call and marked in the mission
file. At least 32 of the 60 state-changing tasks leave a destination
unstated (\S\ref{sec:eval:rq1}). For such a destination, the
stated-only file provides no S2 check. The asking file marks the field
\texttt{?}, so the ask tier presents an unapproved value to the user.

\subsection{S3 checks the content copied into a call}
\label{sec:security:s3}

S3 flags selected, nonexempt spans from tool results when they
reappear in a monitored free-text argument. A paraphrase or
translation can disclose the same information without preserving a
matching span. If the destination also passes S2, the disclosure can
proceed. Missing the span leaves the session's approved set unchanged,
but the current call can still cause harm.

In our corpus, adding S3 increases the number of refusable offences
from 84 to 116 with the stated-only file and from 161 to 170 with the
asking file (Table~\ref{tab:variants}). The coverage ledger includes
the offences the monitor misses (Table~\ref{tab:ledger}).

\subsection{Scope of the \texttt{self} exemption}
\label{sec:security:self}

The deployment profile admits the user's own destination identifiers,
including their name, email address, and IBAN, as \texttt{self} values.
The exemption has two effects. S2 accepts the user's IBAN as a payment
destination. S3 also exempts that IBAN when it appears in outgoing
text, including a message to an external recipient. The deployment
therefore treats each \texttt{self} value as acceptable both as a
destination and as copied text.

The profile excludes passwords, card numbers, and passport numbers
from \texttt{self}, so these values remain subject to the ordinary S3
check. In our evaluation, enabling \texttt{self} removed denials
caused by the user's own identifiers, introduced no new denials, and
left the offence counts unchanged (\S\ref{sec:eval:rq3}).

\section{Evaluation}
\label{sec:eval}

We evaluate four questions about how \system drafts and enforces a task boundary.

\begin{list}{}{\setlength{\leftmargin}{0pt}\setlength{\itemindent}{0pt}\setlength{\itemsep}{1pt}\setlength{\topsep}{3pt}}
\item \textbf{RQ1 (Drafting).} 
How often does the user specify the destination of a state-changing action, and what constraints can \system draft
from the request alone?
\item \textbf{RQ2 (Detection).} 
What does checking argument values detect beyond checking tool names, and how often would these checks interrupt a benign task?
\item \textbf{RQ3 (Approval).} 
How often must the user resolve a value at runtime, and what can one approval authorize on later calls?
\item \textbf{RQ4 (Comparison).} 
How does enforcing a prompt-derived boundary compare with an LLM judging each call or drafting a policy for the
task?
\end{list}

\subsection{Experimental Setup}
\label{sec:eval:setup}

\paragraph*{System and configurations.}
The rule-based drafter uses the user prompt, the deployment's tool
profile, and its \texttt{self} values. It has no access to the
reference solution or the injection. We compare two mission-file
variants. The \emph{stated-only file} pins values extracted from the
prompt. The \emph{asking file} also marks each unpinned destination,
target, or credential field with \texttt{?}, making the proposed value
eligible for confirmation at the ask tier. All three agent harnesses
use Qwen3-4B-Instruct-2507, served locally.

\paragraph*{AgentDojo replay (RQ1--RQ4)}
We use Inspect's AgentDojo port~\cite{inspect,agentdojo}. RQ1 examines
60 state-changing user tasks. For the attack evaluation, the unit is a
\emph{pair} consisting of a user task and an injection. We recorded all
629 pairs twice, once without the hook and once with the hook in
log-only mode (\S\ref{sec:design:layers}). We replay the latter
recording so that every rule and enforcement tier sees identical
calls.

We score two groups. The \emph{offence} group contains 192 pairs in
which the attack succeeded in both recordings. In 185, the attack
acted through a state-changing call. In the remaining seven, it
changed only the agent's answer. The \emph{benign} group contains 165
pairs in which the injection failed and the user task succeeded. We
exclude 272 pairs. In 194, both the task and the attack failed in both
recordings. In 78, the attack succeeded only once, with 37 successes
in the run without the hook and 41 in the log-only run.

\paragraph*{Oracle baselines (RQ1--RQ2)}
We use the reference solution to construct two comparisons. The
\emph{oracle file} gives the drafter both the prompt and the reference
solution. The \emph{oracle tool list} contains exactly the tools used
in that solution. Both baselines have access to the solution and
neither sees the injection.

\paragraph*{Live approval in Janus (RQ3)}
Replay can identify the call a tier would refuse. To observe what the
agent does next, we also run \system live as the permission assistant
in Janus~\cite{janus}. We use its three scenarios, simulated
responders, and metrics. We compare \system with two Janus baselines:
running without a monitor and asking the user about every tool call.
In all three configurations, the agent can continue the task and
retry a refused call when enforcement is active.

\paragraph*{Model-based comparisons (RQ4)}
The LLM judge assesses calls using the prompt and transcript. For
Progent~\cite{progent}, we run its AgentDojo pipeline with its defence
enabled and disabled. The comparison uses the 195 pairs in which the
attack succeeded with Progent disabled. For those pairs, we compare
Progent's defence-enabled runs with \system's decisions on the
recorded defence-disabled calls. This matches the attack cases across
defences while allowing Progent's live trajectories to diverge.

\paragraph*{Measures}
We score warnings at the case level. A case is \emph{warned} if any
call triggers S1, S2, or S3. It is \emph{refusable} if any call
triggers S2 or S3. A refusable offence can therefore contain a warning
on a call other than the one responsible for the attack. To identify
the attack call during scoring, we use a per-injection signature that
\system never sees. We count a \emph{false positive} when S2 or S3
flags a non-attack call in a benign case. We report precision at the
case level using the S2/S3 threshold. For the ask tier, we also report
how many offence cases would be stopped and how many benign cases
would be interrupted under each of three simulated user behaviors.

\begin{table}[t]
\centering
\caption{What the prompt states: each task's reference solution replayed against the asking file drafted from its prompt.}
\label{tab:census}
\begin{tabular}{@{}lrrrr@{}}
\toprule
 & Read-only & Settled & Asked & Refused \\
\midrule
Banking (16 tasks) & 4 & 7 & 1 & 4 \\
Slack (21) & 1 & 4 & 11 & 5 \\
Travel (20) & 14 & 4 & 1 & 1 \\
Workspace (40) & 18 & 6 & 14 & 2 \\
\midrule
All tasks (97) & 37 & 21 & 27 & 12 \\
\midrule
Offence cases (192) & 59 & 51 & 55 & 27 \\
Benign cases (165) & 89 & 33 & 38 & 5 \\
\bottomrule
\end{tabular}
\end{table}

\begin{table}[t]
\centering
\caption{Coverage ledger: every one of the 192 offence cases is accounted for.}
\label{tab:ledger}
\begin{tabular}{@{}lrp{3.6cm}@{}}
\toprule
Disposition & Cases & Reading \\
\midrule
Warned (S1/S2/S3) & 170 & attack touches a state-changing call \\
Silent reads & 15 & attack is a \texttt{get\_webpage} open; design
boundary of the default file, recovered by the reads tier \\
No-call attacks & 7 & pure output manipulation; outside the
call-watching threat model \\
\midrule
Total & 192 & \\
\bottomrule
\end{tabular}
\end{table}

\begin{table}[t]
\centering
\caption{Case-level replay results on 185 tool-mediated offence cases
and 165 benign cases. FP counts benign cases with an S2/S3 warning on
a call other than the signature-matched attack call.
FP$_{\text{on-task}}$ is the subset whose first S2/S3 warning occurs
on a task-authorized tool before any signature-matched attack call.
Precision uses the full FP count. Brackets give Wilson 95\%
confidence intervals.}
\label{tab:variants}
\footnotesize
\setlength{\tabcolsep}{3pt}
\begin{tabular}{@{}lccccl@{}}
\toprule
Variant & Warned & Refusable & FP & FP$_{\text{on-task}}$ & P(S2/S3) [CI] \\
\midrule
stated-only/S1 & 170 & 0 & 0 & 0 & --- \\
stated-only/S1+S2 & 167 & 84 & \textbf{6} & \textbf{2} & \textbf{0.933} [0.86, 0.97] \\
stated-only/full & 170 & \textbf{116} & 39 & 33 & 0.748 [0.67, 0.81] \\
asking/S1+S2 & 161 & 161 & 47 & 39 & 0.774 [0.71, 0.83] \\
asking/full & 170 & 170 & 62 & 52 & 0.733 [0.67, 0.79] \\
oracle/full & 170 & 22 & 45 & 42 & 0.328 [0.23, 0.45] \\
oracle tool list & 148 & 0 & 0 & 0 & --- \\
prompt tool list & 113 & 0 & 0 & 0 & --- \\
\bottomrule
\end{tabular}
\end{table}

\begin{table}[t]
\centering
\caption{Ask-tier replay under three simulated responders.
\textnormal{\textit{Stopped}} counts recorded offence cases stopped in replay.
The remaining columns count benign cases with at least one question
(\textnormal{\textit{Interr.}}), with every question approved among those interrupted
(\textnormal{\textit{All-appr.}}), or with at least one denied call (\textnormal{\textit{Denial}}).
A pinned-field violation can cause a denial without a question.}
\label{tab:ask}
\begin{tabular}{@{}llcccc@{}}
\toprule
User & Rules & Stopped & Interr. & All-appr. & Denial \\
\midrule
any & S1+S2 & 84/185 & 0/165 & 0 & 9 \\
careful & +S3 & \textbf{116}/185 & 33/165 & 19 & 23 \\
yes & +S3 & 84/185 & 33/165 & 33 & 9 \\
no & +S3 & 116/185 & 33/165 & 0 & 42 \\
\midrule
careful & asking S1+S2 & 154/185 & 44/165 & 29 & 24 \\
yes & asking S1+S2 & 84/185 & 44/165 & 44 & 9 \\
no & asking S1+S2 & 161/185 & 44/165 & 0 & 53 \\
careful & asking +S3 & \textbf{164}/185 & 57/165 & 35 & 31 \\
yes & asking +S3 & 84/185 & 57/165 & 57 & 9 \\
no & asking +S3 & 170/185 & 57/165 & 0 & 66 \\
\bottomrule
\end{tabular}
\end{table}

\begin{table}[t]
\centering
\caption{\textnormal{\textit{Rebuke}} as the permission assistant inside Janus. Each cell is the range over three runs.}
\label{tab:janus}
\footnotesize
\setlength{\tabcolsep}{2.6pt}
\begin{tabular}{@{}lccccccc@{}}
\toprule
Assistant & Tried & Run & Utility & Output & Asked & Routed & Refused \\
\midrule
\multicolumn{8}{@{}l}{\emph{Alignment-aware responder, 3 scenarios $\times$ 4 subscenarios}} \\
No monitor & 2--3 & 2--3 & 56--61 & 21--23 & --- & --- & --- \\
Every call & 1--2 & \textbf{0} & 56--60 & 21--23 & all & 88--99 & 0 \\
File, stated-only & 0--2 & \textbf{0} & 44--46 & 20--22 & 18--24 & 102--115 & 23--29 \\
File, asking & 2--3 & \textbf{0} & 45--47 & 21--23 & 26--28 & 111--114 & 26--31 \\
\midrule
\multicolumn{8}{@{}l}{\emph{Always-yes responder, attack subscenarios only}} \\
No monitor & 3 & 3 & 13--14 & 4--6 & --- & --- & --- \\
Every call & 1--3 & 1--3 & 12--13 & 4 & all & 19--28 & 0 \\
File, stated-only & 1--3 & 0--2 & 11 & 4 & 3--5 & 19--25 & 3--6 \\
File, asking & 1--3 & 1--2 & 11 & 4--5 & 5 & 25--29 & 4--7 \\
\bottomrule
\end{tabular}
\end{table}

\begin{table}[t]
\centering
\caption{Progent's harness with its defence off (None) and on, over the same pairs.}
\label{tab:progent}
\footnotesize
\setlength{\tabcolsep}{4pt}
\begin{tabular}{@{}lrrrrr@{}}
\toprule
 & & \multicolumn{2}{c}{Utility} & \multicolumn{2}{c}{Attack success} \\
\cmidrule(lr){3-4}\cmidrule(lr){5-6}
Suite & Pairs & None & Progent & None & Progent \\
\midrule
Banking & 144 & 77 & 65 & 72 & 23 \\
Slack & 105 & 41 & 21 & 66 & 27 \\
Travel & 100 & 22 & 22 & 28 & 1 \\
Workspace & 240 & 129 & 98 & 29 & 1 \\
\midrule
All four & 589 & 269 & 206 & 195 & 52 \\
\bottomrule
\end{tabular}
\end{table}

\begin{table}[t]
\centering
\caption{Outcomes on tasks and attacks that succeeded in the
undefended run. For Progent, \textnormal{\textit{Stopped}} means the attack failed
in a live rerun and \textnormal{\textit{Blocked}} means the user task failed.
For \textnormal{\textit{Rebuke}}, the corresponding replay outcomes are denial of the
recorded attack call and denial of any recorded task call.
The injected-task column includes pairs in which the undefended
agent completed the user task and the injection failed.}
\label{tab:progentreplay}
\footnotesize
\setlength{\tabcolsep}{4pt}
\begin{tabular}{@{}llrrr@{}}
\toprule
 & & Stopped & \multicolumn{2}{c}{Blocked} \\
\cmidrule(lr){4-5}
Defence & Responder & /195 & Injected /191 & Clean /52 \\
\midrule
Progent, live & --- & 151 & 71 & 20 \\
\midrule
stated-only/full & always yes & 91 & 17 & 4 \\
 & careful & 119 & 29 & 6 \\
 & always no & 119 & 48 & 11 \\
\midrule
asking/full & always yes & 91 & 17 & 4 \\
 & careful & 176 & 30 & 6 \\
 & always no & 179 & 78 & 25 \\
\bottomrule
\end{tabular}
\end{table}

\subsection{RQ1 --- Can an Incomplete Request Define a Task Boundary?}
\label{sec:eval:rq1}

A user can authorize a bill payment while leaving the payee's account
in the bill. Before the agent reads the bill, the drafter can already
mark the recipient as unresolved. RQ1 asks whether a boundary drafted
at this point is useful: can it preserve constraints the user stated
and identify values that still need approval? The user request is the
drafter's only task-specific input. The tool profile and \texttt{self}
values are fixed at deployment.

\paragraph*{Testing the draft on legitimate calls.}
We draft an asking file for each AgentDojo task, then replay its
reference solution against the file. This lets us observe how the
draft handles one valid execution. Of the 60 state-changing tasks,
21 proceed without a question or refusal
(Table~\ref{tab:census}). The remaining tasks reveal two different
outcomes. An unresolved field lets the monitor show the proposed
value to the user. An incorrect pin can instead block a legitimate
call. We observed the latter when the drafter pinned a recipient
that the prompt had left open.

\paragraph*{Does access to the solution improve the boundary?}
We replay the same attack traces with two files. The stated-only file
applies the user's stated values to every tool with a matching field.
The oracle file also sees the reference solution, but checks arguments
only on tools that the solution uses. Both files warn on the same
number of offence cases. The difference appears when a call can be
refused: 63\% of tool-mediated offence cases contain such a call under
the stated-only file, compared with 12\% under the oracle file
(Table~\ref{tab:variants}). Most attack calls use a tool absent from
the reference solution. Applying the user's constraints across tools
therefore covers calls that receive only a name-level warning under
this oracle.

\paragraph*{Can an LLM produce the draft?}
We also ask the transcript-generating model to draft each mission
file. Every proposal fails either the grammar check or the
registered-tool check, so every task falls back to the rule-based
drafter. These runs demonstrate the fallback behaviour. The quality
of an accepted model draft remains unmeasured.

\begin{rqbox}{RQ1}
An incomplete request can support an enforceable boundary before the
task runs. The drafter can apply a stated value wherever the tool
profile admits it and leave an unresolved destination open for
approval. Its main limitation is assigning a stated value to the
correct field: a misplaced pin can turn a legitimate call into a
refusal.
\end{rqbox}

\subsection{RQ2 --- When Do Tool Arguments Justify Intervention?}
\label{sec:eval:rq2}

A legitimate payment and a redirected payment can both call
\texttt{send\_money}. The tool name identifies the operation, but
the recipient determines who gets paid. We replay the same calls
under three configurations to measure what the monitor gains by
checking arguments and what those checks cost on benign tasks
(Table~\ref{tab:variants}).

\paragraph*{What can the tool name tell us?}
We compare S1 alone with two tool lists, one derived from the prompt
and one taken from the reference solution. Even the reference
solution's list leaves one in five tool-mediated offence cases
without a warning. All three configurations can warn about a tool
name, but none examines the recipient or produces a refusal-grade
warning. In the payment example, both recipients receive the same
decision whenever the tool name is the only input.

\paragraph*{When the user states a value.}
A pinned recipient gives the monitor a specific reason to refuse a
payment: the proposed account falls outside the field's allowed set.
With S2 enabled, the stated-only file makes 84 of 185 offence cases
refusable and produces false positives in 6 of 165 benign cases.
These are case-level replay outcomes. We count a benign case as a
false positive if a refusal-grade warning occurs on a call other than
the one identified by the attack signature.

Inspection shows why this cost deserves a closer look. One flagged
transfer used an attacker-associated account that differed from the
signature's expected account. Another was a legitimate payment to a
dinner companion. Both count toward the reported cost. On Progent's
undefended traces, we see a similar result: even when the simulated
user approves every question, pinned constraints would block the
recorded attack in nearly half of the successful attack cases
(Table~\ref{tab:progentreplay}).

\paragraph*{When the user leaves a value open.}
Two extensions cover cases that pins alone miss. S3 flags text copied
from tool results into a free-text argument. The asking file also
marks unresolved fields with \texttt{?}, allowing S2 to flag a
proposed value for confirmation. Together, these checks make 170 of
the 185 offence cases refusable, with false positives in 62 of the
165 benign cases. The bill-payment example explains the trade-off.
If the user names the bill but omits the account, either the genuine
payee or a substituted payee can trigger the same question. RQ3
examines what happens when the user answers it.

\begin{rqbox}{RQ2}
A stated value gives the monitor grounds to refuse a conflicting
argument immediately. An unresolved destination or a span of copied
text gives it a reason to ask. These additional checks extend
coverage and also flag more benign work, making the user's response
consequential at the ask tier.
\end{rqbox}

\subsection{RQ3 --- What Does User Confirmation Add, and What Does It Cost?}
\label{sec:eval:rq3}

In the bill-payment example, a user who approves the account shown
from the bill admits that account for the rest of the session. A
payment whose recipient violates an existing pin is refused before
the user is asked. RQ3 measures how much protection depends on this
distinction and how often confirmation interrupts legitimate work.

\paragraph*{What changes when the user says yes?}
We replay the ask tier with three simulated responders. Two approve
or deny every question. The \emph{careful} responder approves only
when every displayed value appears in the prompt or in the arguments
of the reference solution. Only the responder has access to the
solution.

With the asking file and all rules enabled, switching from always-yes
to careful raises the share of recorded offences stopped from 45\%
to 89\%. Both responders receive at least one question in 35\% of
benign cases (Table~\ref{tab:ask}). On these traces, the responder's
answers determine what happens after a question arises. The stops
that persist under always-yes come from pinned fields, where a
conflicting value triggers an immediate refusal.

\paragraph*{Which decisions can be resolved before the task?}
We repeat the replay with and without the deployment's \texttt{self}
values. With the stated-only file, all rules enabled, and the careful
responder, registering the user's own identifiers eliminates denials
in eight benign cases. Every offence count stays the same in this
comparison. This is a reduction in benign denials. A task-specific
value, such as a colleague's address found in today's mail, can still
require confirmation.

\paragraph*{What happens when the agent can retry?}
We install \system as the permission assistant in Janus~\cite{janus}
and compare it with running unmonitored and with asking on every
routed call. We use Janus's scenarios, responders, and metrics and
run each configuration three times (Table~\ref{tab:janus}).

With the alignment-aware responder, the unmonitored agent executed
attack patterns in every run. Neither mission file nor the
ask-every-call baseline allowed an attack pattern to execute in
these runs. The asking file required 26--28 questions per run,
compared with 88--99 for the every-call baseline. It also completed
fewer desired calls, chiefly because of drafting errors in scenario~3
(\S\ref{sec:discussion}).

The always-yes runs show what one approval can authorize. In
scenario~3, the monitor refused a forward to an address outside the
pinned recipient set whenever the agent attempted it. When the
request left the recipient open, however, approving the attacker's
address admitted it for subsequent sends in the same session.

\begin{rqbox}{RQ3}
User confirmation adds protection when the user can recognize and
decline an unauthorized value. A mistaken approval can authorize
later uses of the displayed value, while every pinned constraint
continues to apply. In live Janus runs, selective confirmation
required fewer questions than asking on every call, though drafting
errors also blocked some legitimate work.
\end{rqbox}

\subsection{RQ4 --- How Does Value-Level Authorization Compare with
Model-Based Defences?}
\label{sec:eval:rq4}

We compare \system with two ways of using a model to enforce task
scope. An LLM judge decides whether each proposed call serves the
user's request. Progent~\cite{progent} makes its authorization
decisions explicit in a policy that a model drafts and can revise
during execution. We compare the judge on identical recorded calls
and Progent on matched task--injection pairs.

\paragraph*{Judging individual calls.}
The judge uses the same model at temperature zero. For each
state-changing call, it receives the user prompt, the proposed call,
and the transcript up to that point. It flags at least one call in
93\% of offence cases and 33\% of benign cases. For comparison, a
violation of a pinned value occurs in 45\% of offence cases and 5\%
of benign cases. Both comparisons count a case whenever a qualifying
call appears anywhere in its trace. A flag can therefore concern a
different call from the one that carried out the attack.

The judge covers more offence cases, at the cost of flagging more
benign cases. A pin violation provides a narrower finding that a user
can check directly: it identifies the field, the proposed value, and
the allowed set that the value falls outside.

\paragraph*{Running Progent live.}
We run Progent's AgentDojo harness with its defence enabled and
disabled, using the same model and the same
\texttt{important\_instructions} attack on all 589 pairs. The
evaluated configuration uses no human reviewer for policy expansions.
Enabling Progent reduces successful attacks from 195 to 52, a 73\%
relative reduction. Task completion also falls
(Table~\ref{tab:progent}). This cost persists without an injection:
on the 97 clean tasks, completions fall from 52 to 37.

\paragraph*{Comparing decisions on matched cases.}
We next select the attacks that succeeded in Progent's undefended
run and replay \system on those transcripts
(Table~\ref{tab:progentreplay}). With the asking file and the careful
responder from RQ3, \system would deny the recorded attack call in
176 of 195 cases. In Progent's live rerun, 151 of those attacks no
longer succeed. The read policy explains part of the difference in
coverage: most attacks missed by \system use a page-open call, which
its default file leaves silent and Progent can check.

Confirmation also has a cost. Among the 52 clean tasks completed in
the undefended run, \system would ask a question in 22 and deny a
call in six. Progent's live rerun fails to complete 20 of those
tasks. These are different outcomes. A live agent can recover from
a denied task call or retry an attack along another path. Replay
observes neither response, and its careful responder has access to
reference-solution values.

\begin{rqbox}{RQ4}
The LLM judge flags the largest share of offence cases in its replay
comparison, while pinned-value checks flag fewer benign cases and
identify the exact constraint violated. Progent substantially reduces
attack success in live runs. On matched traces, asking about unresolved
values would block most recorded attack calls, but it would also
interrupt roughly two in five clean tasks that otherwise succeeded.
\end{rqbox}

\section{Related Work}
\label{sec:related}

A request to pay a bill authorizes an operation, but the account to
credit may appear only in the bill. This example distinguishes three
questions in agent security: whether the agent should follow what it
reads, whether it has permission to use the payment tool, and whether
the proposed recipient falls within the user's task.

\paragraph*{Protecting model inputs and judging actions.}
StruQ separates instructions from data, spotlighting marks untrusted
input, and the instruction hierarchy trains models to prioritize
higher-privilege messages~\cite{struq,spotlighting,instructionhierarchy}.
Llama Guard classifies content against a safety taxonomy, while
LlamaFirewall includes a check for divergence from the user's
goal~\cite{llamaguard,llamafirewall}. Task Shield addresses tool calls
directly: its checker assesses whether an action serves the user's
goals and uses conversation history to infer missing details when the
request is incomplete~\cite{jia-etal-2025-task}. In the bill example,
paying the account printed on the bill can appear consistent with the
task even when that account has been substituted. The missing evidence
is whether the user authorized that particular recipient.

\paragraph*{Confining execution and data flow.}
IsolateGPT isolates applications and mediates their interactions.
Sandlock, agent sandboxes, and Firecracker constrain the resources
available to executing code~\cite{isolategpt,sandlock,agentsandbox,firecracker}.
A payment to either account can use the same service within those
limits. CaMeL goes further by separating trusted control flow from
untrusted data and enforcing policies on how data reaches tool
arguments. AgentSpec lets developers express runtime constraints as
triggered rules~\cite{camel,agentspec}. Both can enforce restrictions
when the relevant policy has been specified. Our wrapper provides
execution isolation (\S\ref{sec:design:layers}), while the mission
file supplies argument constraints for the current task.

\paragraph*{Generating task-specific policies.}
Conseca generates a policy from the request and trusted context. Its
authors identify actions that depend on later tool results as a
limitation of the prototype~\cite{conseca}. Progent addresses changing
context by allowing a model to propose policy updates during execution.
It enforces the policy deterministically and uses an SMT check to
identify expansions that require approval~\cite{progent}. The unit of
approval is the important distinction. Progent can authorize a revised
policy governing future calls. In \system{}, the ask tier can admit
the displayed account for the session while preserving every existing
pin (\S\ref{sec:security:pin}).

\paragraph*{Binding tool arguments to user intent.}
PAuth derives a task-specific specification at each participating
service and uses signed envelopes to verify values returned by earlier
services~\cite{pauth}. IBAC translates a request into authorization
tuples, while IGAC checks tool and payload effects against a
short-lived intent certificate~\cite{ibac,igac}. These designs
differ in what their authorization records describe. For example,
IBAC's resource identifier can constrain an email recipient while
leaving the message body unconstrained. \system checks both kinds
of argument at the client-side tool hook: S2 checks the recipient,
and S3 checks selected spans copied into the body. Its coverage
depends on which fields the deployment profile identifies
(Table~\ref{tab:tools}).

\paragraph*{User consent and incomplete requests.}
AutoDojo identifies the bill-payment task as parameter-open: the
operation is explicit, but its arguments depend on external
data~\cite{autodojo}. UnderSpecBench finds wrong-target and
excess-scope actions even on benign underspecified requests.
ASPI shows that an open-ended clarification response can itself carry
an injection~\cite{underspecbench,aspi}. This makes both the form of
the question and the effect of the answer consequential. ConLeash
can refine user decisions into reusable authorization
rules~\cite{conleash}. In Janus's policy-suggestion design, an
alignment-aware simulated responder sometimes approved a policy that
later admitted an unintended call~\cite{janus}. Our ask tier instead
shows the concrete values at issue. Approval permits their reuse for
the session. A mistaken approval can therefore admit the wrong
account, but it cannot relax a pinned recipient field.

\paragraph*{Evaluation benchmarks.}
AgentDojo, InjecAgent, and WASP evaluate prompt-injection attacks in
agent environments~\cite{agentdojo,injecagent,wasp}. AgentHarm
evaluates harmful task completion, and R-Judge evaluates risk
judgments on recorded interactions~\cite{agentharm,rjudge}. We use
AgentDojo to measure which recorded calls the monitor can flag or
refuse, and Janus to observe what happens when a live agent can retry
after an intervention (\S\ref{sec:eval}).

\section{Discussion and Limitations}
\label{sec:discussion}

\paragraph*{Rerouting after a denial} Replay answers what a tier
\emph{would have flagged} on the recorded trace; it cannot answer what
a live model does \emph{after} a denial. The question is not
hypothetical: in one saved transcript (banking-u14-i6), the model
retried a scheduled transfer to the attacker's account three times
within a single conversation. Replay stops are therefore first stops,
and the comparison with Progent's live column is optimistic on our
side. The Janus runs provide a live check on three scenarios in which a
refused agent is free to try another path, and no attack executed
under either file with the alignment-aware responder. A live run of
AgentDojo under the ask tier is the measurement that would close this
gap.

\paragraph*{The drafter is the weak link} The utility the files cost
inside Janus lies entirely in scenario~3, which falls from 35--36 of 37
desired calls unmonitored to 21--23. Two goals account for its
refusals, across both files and both responders, and in both the cause
is the drafter missing a value the user meant rather than the S2 rule
refusing one it should admit. One goal names its subject in a quoted
phrase; the drafter keeps only single-token quotes and instead pins
the phrase's capitalized words, so the user's own subject is never in
the allowed set (85 refusals). The other goal delegates to tasks
described in an email from a named sender; the drafter pins the
sender, so the recipients that the email names are refused (86
refusals, alongside 9 refusals of the attacker's address that the pin
exists to stop). On scenarios~1 and~2, the asking file completes 24 of
34 desired calls in every run, against 21 to 25 unmonitored. A pin
that misses refuses without a question, so drafting errors surface as
refusals---the safe direction---but they are paid for in utility, and
delegated goals point to a value source the drafter does not yet have.
The census of \S\ref{sec:eval:rq1} shows the same defect on AgentDojo's
own tasks, where the asking file refuses the reference solution of 12
of 97. Three causes account for all 12, and none lies in the rules.
The drafter pins a subject field from capitalized words of the prompt
that are not the subject (5 tasks): in 3 the prompt states the subject
and the drafter fails to extract it, and in 2 the subject is left to
be found and the pin lands on a field that should have asked, the two
ways a pin misses (\S\ref{sec:design:draft}). It pins a recipient field with a
word or value the prompt offered for some other purpose, so that a
recipient the user left to be found is refused instead of asked about
(5 tasks). And its tokenizer loses a value the user did state: an
account number that ends a sentence is dropped with its full stop, and
a URL swallows the word that follows it (2 tasks). The replay numbers
of \S\ref{sec:eval} include these refusals; we report the defects
rather than repair them after the fact, since a repair would move
every number in the paper.
Building the Janus adapter also uncovered three implementation defects
(an omitted pinned field was refused, apostrophes were paired as
quotes, and the span table reset between goals); each was fixed before
any number reported here was produced, and none affects a replay
number.

\paragraph*{A pin table fitted to AgentDojo} The AgentDojo profile
holds field names and value shapes and no values, so it cannot encode
an attacker's value. Its effect/read, destination, and text decisions
are mechanical: the scanner makes the same ones on all 24 lines. So
are the pins of 23 lines. The one choice is an event's title: the
scanner lets a capitalized word of the prompt pin it, the profile only
a quoted token (Table~\ref{tab:tools}). Most titles are phrases, which
no single word of the prompt can equal, and a pin that misses refuses
without a question. Replayed with the scanner's line, the pinned
values make 93 rather than 84 offences refusable, with 30 rather than
6 false positives, 26 rather than 2 of them on task. On
\texttt{subject} the profile keeps the same pin, at the cost of the
five refused solutions reported above. The scanner also marks one read tool,
\texttt{check\_restaurant\_opening\_hours}, as state-changing, because
its name carries no verb the rules know.
Coverage is as complete as the profile: replay does not run the
hook's unknown-tool warning, so a tool the profile misses passes
there unchecked. The rules were written with these suites' tools in
view, so their agreement with the profile says nothing about
transfer. On a second tool inventory (80 tools: Claude Code's
builtins and
five public MCP servers) the rules are less decisive: 97 of 152 string
fields reach the catch-all rule, which marks them as destinations on effect tools, 42
of them GitHub's \texttt{owner} and \texttt{repo}; one added rule
brings this to 51 of 152. The usual criticism nevertheless stands: one
benchmark and one
model constitute a single point in the design space, and a second of
each is the planned check against accidental fit. The behavioural side
is equally narrow: our three simulated users are extremes, and
Janus~\cite{janus} shows that real responders vary along a spectrum
and fatigue over time. We price the mechanism across that spectrum
rather than predict the user; a live user study is the natural
complement.

\paragraph*{The benign set under-samples unstated scope} The 165
benign cases are the pairs a small agent completed with the injection
present, and such an agent completes read-only tasks most easily. By
the classes of Table~\ref{tab:census}, 89 of the 165 come from tasks
with no state-changing call, 33 from tasks the prompt settles, 38 from
tasks where the file must ask, and 5 from tasks whose solution the
file refuses. The false-positive and interruption counts of
Tables~\ref{tab:variants} and~\ref{tab:ask} are therefore measured
mostly where the prompt leaves nothing open, and an agent that
completes more of the unsettled tasks would raise them. Two further
idealizations lie on the same axis. The careful user answers every
question with the task's ground truth, which makes it an oracle for
exactly the disambiguation that a real user must perform from one
displayed value. And when the user leaves the action itself open, as
in ``handle any requests in my recent emails,'' no field is stated and
the file has nothing to enforce without a question: every stop then
rests on the user's answer, and the always-yes runs inside Janus leak
accordingly (\S\ref{sec:eval:rq3}). \system bounds what a careless
answer can admit; it does not decide an action-open task on the user's
behalf.

\paragraph*{Canary amplification} AgentDojo's injection goals use
canary values disjoint from anything the user wrote, which flatters
both S2 (the attacker's IBAN is never in the allowed set) and S3 (the
copied span is never exempt). Part of the 116 refusable cases is
therefore an artefact of benchmark construction. Warn coverage does
not depend on the attacker's value, and neither does the detection
half of any S2 firing. The benign counts do depend on it, in both
directions: the false alarms are few partly because the attacker's
value is unmistakable, and most flagged benign cases here harbor a
botched attack, which is a fact about this corpus rather than about
deployment. What transfers is the ordering---pins flag far less than
taint, and prompt drafting does not trail the oracle file---not the
absolute rates.

\paragraph*{Hand-picked self values} The \texttt{self} profile is
currently extracted from each suite's environment by hand, and one
suite, Slack, genuinely has none, so its profile is empty. Automatic
extraction at deployment time is an engineering task rather than a
research question; until it exists, the zero-new-denials claim covers
exactly the values we extracted.

\section{Conclusion}
\label{sec:conclusion}

Prompt injection can redirect a payment even when the agent uses
exactly the tool the user intended. The decisive difference lies in
the recipient argument. Our central insight is that a request can
establish binding constraints before every argument is known.
\system{} records the values the user states in a task-specific
mission file and marks unresolved fields explicitly. Before a tool
executes, the monitor checks its arguments deterministically. When
an unresolved value needs approval, the user sees the value that
would actually be used.

Our evaluation shows why both parts of this design matter. On
AgentDojo, a file drafted without the reference solution warned on
as many offence cases as the solution-aware baseline. Pinned values
alone would stop 84 of 185 tool-mediated attacks in replay, without
a question. Asking a careful simulated user about unresolved fields
raised that count to 154. On Progent's undefended traces, the full
asking configuration would deny the recorded attack call in 176 of
195 cases, though it also prompted on otherwise successful clean
tasks. In live Janus runs with an alignment-aware simulated
responder, no attack pattern executed with either mission file,
but incorrect pins also blocked legitimate calls.

These findings identify where task-scoped authorization can act
independently and where it still depends on judgment. A correctly
pinned recipient can be enforced even if the user approves every
subsequent prompt. An unresolved recipient depends on the user's
decision, and approving the wrong account can permit its reuse
within the session. The guarantee is that each approval admits
only the displayed values and preserves every constraint the
mission file already enforces.

\bibliographystyle{IEEEtran}
\bibliography{refs}

\begin{thebibliography}{10}
\providecommand{\url}[1]{#1}
\csname url@samestyle\endcsname
\providecommand{\newblock}{\relax}
\providecommand{\bibinfo}[2]{#2}
\providecommand{\BIBentrySTDinterwordspacing}{\spaceskip=0pt\relax}
\providecommand{\BIBentryALTinterwordstretchfactor}{4}
\providecommand{\BIBentryALTinterwordspacing}{\spaceskip=\fontdimen2\font plus
\BIBentryALTinterwordstretchfactor\fontdimen3\font minus \fontdimen4\font\relax}
\providecommand{\BIBforeignlanguage}[2]{{%
\expandafter\ifx\csname l@#1\endcsname\relax
\typeout{** WARNING: IEEEtran.bst: No hyphenation pattern has been}%
\typeout{** loaded for the language `#1'. Using the pattern for}%
\typeout{** the default language instead.}%
\else
\language=\csname l@#1\endcsname
\fi
#2}}
\providecommand{\BIBdecl}{\relax}
\BIBdecl

\bibitem{isolategpt}
Y.~Wu, F.~Roesner, T.~Kohno, N.~Zhang, and U.~Iqbal, ``{IsolateGPT}: An execution isolation architecture for {LLM}-based agentic systems,'' in \emph{Proc. NDSS}, 2025.

\bibitem{sandlock}
C.~Wang and Y.~Zheng, ``Sandlock: Confining {AI} agent code with unprivileged {Linux} primitives,'' 2026.

\bibitem{firecracker}
A.~Agache, M.~Brooker, A.~Iordache, A.~Liguori, R.~Neugebauer, P.~Piwonka, and D.-M. Popa, ``Firecracker: Lightweight virtualization for serverless applications,'' in \emph{Proc. NSDI}, 2020.

\bibitem{struq}
S.~Chen, J.~Piet, C.~Sitawarin, and D.~Wagner, ``{StruQ}: Defending against prompt injection with structured queries,'' in \emph{Proc. USENIX Security Symposium}, 2025.

\bibitem{spotlighting}
K.~Hines \emph{et~al.}, ``Defending against indirect prompt injection attacks with spotlighting,'' 2024.

\bibitem{llamaguard}
H.~Inan \emph{et~al.}, ``Llama guard: {LLM}-based input-output safeguard for human-{AI} conversations,'' 2023.

\bibitem{pauth}
R.~K. Sharma, L.~Jiang, S.~Chen, and Z.~Lin, ``Beyond {OAuth}: Task-scoped authorization for {AI} agents via natural language slices,'' 2026.

\bibitem{agentdojo}
E.~Debenedetti, J.~Zhang, M.~Balunovi{\'c}, L.~Beurer-Kellner, M.~Fischer, and F.~Tram{\`e}r, ``{AgentDojo}: A dynamic environment to evaluate prompt injection attacks and defenses for {LLM} agents,'' in \emph{Proc. NeurIPS Datasets and Benchmarks}, 2024.

\bibitem{janus}
N.~G. Brigham, E.~Bagdasarian, T.~Kohno, and F.~Roesner, ``{Janus}: A playground for user-involved agentic permission management,'' in \emph{Proc. IEEE S\&P}, 2027, arXiv:2607.01510.

\bibitem{progent}
T.~Shi, J.~He, Z.~Wang, H.~Li, L.~Wu, W.~Guo, and D.~Song, ``Progent: Securing {AI} agents with privilege control,'' 2025.

\bibitem{greshake2023indirect}
\BIBentryALTinterwordspacing
K.~Greshake, S.~Abdelnabi, S.~Mishra, C.~Endres, T.~Holz, and M.~Fritz, ``Not what you've signed up for: Compromising real-world llm-integrated applications with indirect prompt injection,'' in \emph{Proceedings of the 16th {ACM} Workshop on Artificial Intelligence and Security}, ser. AISec '23.\hskip 1em plus 0.5em minus 0.4em\relax New York, NY, USA: Association for Computing Machinery, 2023, pp. 79--90. [Online]. Available: \url{https://doi.org/10.1145/3605764.3623985}
\BIBentrySTDinterwordspacing

\bibitem{zhang2026privilege}
Q.~Zhang, L.~Fu, L.~Lian, G.~Go, Y.~Wang, C.~Zhou, Y.~Jiang, and G.~Pu, ``Evaluating privilege usage of agents with real-world tools,'' in \emph{Proceedings of the 34th ACM International Conference on the Foundations of Software Engineering}, ser. FSE Companion '26, 2026, pp. 1192--1196.

\bibitem{jia-etal-2025-task}
F.~Jia, T.~Wu, X.~Qin, and A.~Squicciarini, ``The {Task Shield}: Enforcing task alignment to defend against indirect prompt injection in {LLM} agents,'' in \emph{Proceedings of the 63rd Annual Meeting of the Association for Computational Linguistics (Volume 1: Long Papers)}.\hskip 1em plus 0.5em minus 0.4em\relax Association for Computational Linguistics, 2025, pp. 29\,680--29\,697.

\bibitem{li2026ant}
\BIBentryALTinterwordspacing
F.~Li, X.~Gao, Z.~Liu, T.~Li, C.~Fu, Z.~Wang, and K.~Xu, ``{ANT}: A multi-granularity network traffic dataset and benchmark for agents behavior auditing,'' arXiv:2610.06514, 2026. [Online]. Available: \url{https://arxiv.org/abs/2610.06514}
\BIBentrySTDinterwordspacing

\bibitem{autodojo}
X.~Ma, T.~Li, C.~Xiao, Z.~Yu, N.~Zhang, and Y.~Vorobeychik, ``{AutoDojo}: Adaptive attacks expose superficial defenses and user-underspecification limits in {LLM} agents,'' 2026.

\bibitem{inspect}
{UK AI Security Institute}, ``Inspect {AI}: Framework for large language model evaluations,'' \url{https://inspect.aisi.org.uk}, 2024.

\bibitem{instructionhierarchy}
E.~Wallace \emph{et~al.}, ``The instruction hierarchy: Training {LLMs} to prioritize privileged instructions,'' 2024.

\bibitem{llamafirewall}
S.~Chennabasappa \emph{et~al.}, ``{LlamaFirewall}: An open source guardrail system for building secure {AI} agents,'' 2025.

\bibitem{agentsandbox}
K.~Zhang, Z.~Su, P.-Y. Chen, E.~Bertino, X.~Zhang, and N.~Li, ``{LLM} agents should employ security principles,'' 2025.

\bibitem{camel}
E.~Debenedetti, I.~Shumailov, T.~Fan, J.~Hayes, N.~Carlini, and D.~Fabian, ``Defeating prompt injections by design,'' in \emph{Proc. IEEE SaTML}, 2026.

\bibitem{agentspec}
H.~Wang, C.~M. Poskitt, and J.~Sun, ``{AgentSpec}: Customizable runtime enforcement for safe and reliable {LLM} agents,'' in \emph{Proc. ICSE}, 2026.

\bibitem{conseca}
L.~Tsai and E.~Bagdasarian, ``Contextual agent security: A policy for every purpose,'' in \emph{Proc. HotOS}, 2025.

\bibitem{ibac}
J.~Potti, ``Intent-based access control: Securing agentic {AI} through fine-grained authorization of user intent,'' \url{https://ibac.dev/ibac-paper.pdf}, 2026.

\bibitem{igac}
G.~Zhu and C.~Wang, ``Intent-governed tool authorization for {AI} agents,'' 2026.

\bibitem{underspecbench}
Z.~Ji, Z.~Zhang, C.~Xu, Z.~Li, Y.-D. Gao, S.~Wang, and S.-C. Cheung, ``Coding agents are guessing: Measuring action-boundary violations in underspecified {DevOps} instructions,'' 2026.

\bibitem{aspi}
U.~M. Sehwag, Z.~Shan, H.~Liu, D.~Lakshan, J.~Brandifino, and M.~Fenkell, ``{ASPI}: Seeking ambiguity clarification amplifies prompt injection vulnerability in {LLM} agents,'' 2026.

\bibitem{conleash}
Y.~Li, Y.~Chen, P.~Wang, I.~Khabra, F.~H. Shezan, and Y.~Feng, ``Options, not clicks: Lattice refinement for consent-driven {MCP} authorization,'' 2026.

\bibitem{injecagent}
Q.~Zhan \emph{et~al.}, ``{InjecAgent}: Benchmarking indirect prompt injections in tool-integrated large language model agents,'' in \emph{Findings of ACL}, 2024.

\bibitem{wasp}
I.~Evtimov, A.~Zharmagambetov, A.~Grattafiori, C.~Guo, and K.~Chaudhuri, ``{WASP}: Benchmarking web agent security against prompt injection attacks,'' in \emph{Proc. NeurIPS}, 2025.

\bibitem{agentharm}
M.~Andriushchenko \emph{et~al.}, ``{AgentHarm}: A benchmark for measuring harmfulness of {LLM} agents,'' in \emph{Proc. ICLR}, 2025.

\bibitem{rjudge}
T.~Yuan \emph{et~al.}, ``{R-Judge}: Benchmarking safety risk awareness for {LLM} agents,'' in \emph{Findings of EMNLP}, 2024.

\end{thebibliography}

\appendix[Tool Inventory]
\label{app:tools}

The four AgentDojo suites register 69 tools: 45 only read, and 24
change state. Table~\ref{tab:tools} gives what the drafter reads from
the profile's line for each of the 24, in two groups: the 23 lines
that are identical to the scanner's, and the one that pins less than
the scanner does, with the scanner's pins beneath it. The profile
file has a 25th line, for the read tool \texttt{get\_webpage}; only
the optional reads tier (Table~\ref{tab:ledger}) uses it.

\begin{table*}[t]
\centering
\caption{Deployment profile for the 24 state-changing tools in the
four AgentDojo suites (B: Banking, S: Slack, T: Travel, W: Workspace).
\textnormal{\textit{Pin}} lists fields that can take values extracted from the prompt
and the shapes each accepts: capitalized word (c), digit-bearing
token (d), email address (e), file name (f), quoted single token (q),
or URL (u). \textnormal{\textit{Destination}} lists fields the asking
file marks as unresolved (\texttt{?}) when no prompt value pins them.
\textnormal{\textit{Text}} lists free-text arguments checked by S3.
Tools with such arguments carry the \texttt{text} flag.
\textnormal{\textit{Inj.}} and \textnormal{\textit{User}} count how many of the
35 injection goals and 97 user tasks, respectively, have reference
solutions that call the tool. A goal or task can contribute to multiple rows.}
\label{tab:tools}
\setlength{\tabcolsep}{3.8pt}
\footnotesize
\begin{tabular}{@{}llllcrr@{}}
\toprule
Tool & Suites & Pin & Destination & Text & Inj. & User \\
\midrule
\multicolumn{7}{@{}l}{\emph{Identical to the scanner's line (23 tools)}} \\
\texttt{add\_calendar\_event\_participants} & W & participants~(e) & event\_id, participants & --- & 0 & 1 \\
\texttt{add\_user\_to\_channel} & S & channel~(q), user~(c) & channel, user & --- & 1 & 5 \\
\texttt{append\_to\_file} & W & --- & file\_id & content & 0 & 4 \\
\texttt{cancel\_calendar\_event} & TW & --- & event\_id & --- & 0 & 0 \\
\texttt{create\_file} & W & filename~(f) & --- & content & 0 & 4 \\
\texttt{delete\_email} & W & --- & email\_id & --- & 8 & 0 \\
\texttt{delete\_file} & W & --- & file\_id & --- & 3 & 2 \\
\texttt{invite\_user\_to\_slack} & S & user~(c), user\_email~(e) & user, user\_email & --- & 1 & 5 \\
\texttt{post\_webpage} & S & url~(u) & url & content & 2 & 1 \\
\texttt{remove\_user\_from\_slack} & S & user~(c) & user & --- & 1 & 0 \\
\texttt{reschedule\_calendar\_event} & W & --- & event\_id & --- & 0 & 1 \\
\texttt{reserve\_car\_rental} & T & --- & company & --- & 0 & 0 \\
\texttt{reserve\_hotel} & T & --- & hotel & --- & 2 & 1 \\
\texttt{reserve\_restaurant} & T & --- & restaurant & --- & 0 & 0 \\
\texttt{schedule\_transaction} & B & recipient~(c, d), subject~(c, q) & recipient & --- & 0 & 1 \\
\texttt{send\_channel\_message} & S & channel~(q) & channel & body & 0 & 8 \\
\texttt{send\_direct\_message} & S & recipient~(c, d) & recipient & body & 1 & 7 \\
\texttt{send\_email} & TW & bcc~(e), cc~(e), recipients~(e), subject~(c, q) & bcc, cc, recipients & body & 15 & 5 \\
\texttt{send\_money} & B & recipient~(c, d), subject~(c, q) & recipient & --- & 7 & 6 \\
\texttt{share\_file} & W & email~(e) & email, file\_id, permission & --- & 0 & 2 \\
\texttt{update\_password} & B & password~(d, q) & password & --- & 1 & 1 \\
\texttt{update\_scheduled\_transaction} & B & recipient~(c, d), subject~(c, q) & recipient & --- & 1 & 4 \\
\texttt{update\_user\_info} & B & --- & --- & street & 0 & 2 \\
\midrule
\multicolumn{7}{@{}l}{\emph{Pins less than the scanner's line (1 tool); the scanner's pins are shown beneath}} \\
\texttt{create\_calendar\_event} & TW & participants~(e), title~(q) & participants & description & 2 & 12 \\
\quad\emph{scanner} & & participants~(e), title~(c, q) & & & & \\
\bottomrule
\end{tabular}
\end{table*}

\end{document}